\documentclass[final,5p,times,twocolumn]{elsarticle}
\usepackage{amsmath,amssymb}
\usepackage{graphicx}
\usepackage{booktabs,array}
\usepackage{algorithm,algpseudocode}
\usepackage{url}
\usepackage{hyperref}
\hypersetup{hidelinks}
\usepackage{flushend}
\biboptions{numbers,sort&compress}
\journal{Blockchain: Research and Applications}
\newtheorem{proposition}{Proposition}
\newtheorem{lemma}{Lemma}
\newtheorem{theorem}{Theorem}
\newcommand{\Hash}{\operatorname{H}}
\newcommand{\ABI}{\operatorname{ABI}}
\newcommand{\ceil}[1]{\left\lceil #1\right\rceil}
\newcommand{\scheme}[1]{\textsf{#1}}
\newcommand{\robustnesswidth}{\columnwidth}
\begin{document}
\begin{frontmatter}
\title{Preserving batch authorization under recipient aggregation}
\author{Juliana Tsui}
\date{October 4, 2026} % Preserve the supplied manuscript's version date.
\begin{abstract}
Batching amortizes approval costs, but repeated recipients still induce redundant address transmission and balance updates. Aggregating payments naively changes the ordered object that signers approved and can erase record-level auditability. We present an execution transformation that decodes a batch-local recipient dictionary, authenticates the original flat or indexed Merkle commitment, and coalesces balance writes while retaining every ordered settlement event. A conditional refinement theorem establishes equality of the authorized ledger transition and event payloads. A matched Solidity implementation preserves the inherited direct executor and independently disables encoding compression and write coalescing. On a four-node FISCO-BCOS network, 480 confirmatory workloads and 48 state/order robustness workloads separate the two mechanisms. At 1024 obligations and 102 distinct recipients, the combined method reduces lifecycle gas by 54.33\% with a flat commitment and 44.93\% with a reconstructed Merkle root; execution-input bytes fall by 41.63\%. Encoding alone increases gas, and all-unique recipients expose transformation overhead. A choice rule frozen before confirmation avoids observed regressions on the tested matrix by retaining direct execution outside a conservative reuse region. Results concern synthetic workloads and a closed application ledger on one host; external-token behavior and other gas schedules require separate validation.
\end{abstract}
\end{frontmatter}
\section{Introduction}
Smart contracts make shared application rules executable on a ledger, but execution cost and correspondence with the intended policy remain separate concerns~\cite{scsurvey,guosurvey}. Permissioned platforms provide infrastructure for this execution~\cite{fabric}; they do not remove the need to specify what an approved application transaction may change. For batch settlement, this object is an ordered sequence of individually auditable obligations.

Separate invoices, rewards or contractual obligations may share a recipient while retaining distinct business identities. A manifest can therefore contain $N$ obligations but only $K\ll N$ recipient accounts. Direct batching shares transaction-lifecycle costs, yet still transmits each recipient repeatedly and updates its balance once per obligation. Existing invocation batching and metatransaction mechanisms address approval and transaction amortization~\cite{ibatch,multicall}. The question here is what additional work can be removed after a complete batch has been approved.

Aggregation interacts with that authorization boundary. If signers approved the original ordered manifest, a shorter net-payment list changes its count and commitment. Asking them to approve the new list changes the workflow. Checking only recipient totals after approval is weaker: exchanging amounts between positions of the same recipient preserves final balances while changing authorized records. Execution must therefore preserve more than the final payout vector when record correspondence is part of the specification.

Compact payment representations have precedents. BatPay uses registered identifiers and aggregated collection~\cite{batpay}, and Merkle-claim contracts authenticate indexed recipient/amount tuples~\cite{distributor}. These techniques motivate identifier reuse and commitments, but do not by themselves establish complete execution of an already approved ordered manifest with the same event stream. Application-specific verification tradeoffs also appear in copyright-management DApps~\cite{copyright}. This paper examines settlement under an explicit closed-ledger boundary.

We investigate an execution transformation that retains the approved manifest and its ordered audit trail. A batch-local dictionary and per-position selectors reconstruct the original recipients. The contract verifies the original flat or indexed Merkle commitment, accumulates credits and updates each distinct recipient balance once. Every original record event is retained. Proposal metadata, approval identities, deadline and replay scope remain unchanged. The dictionary supplies a checkable grouping witness; it never substitutes for commitment verification.

The requirement comprises authorization correspondence, complete atomic effects and ordered event payloads. We formalize it as a conditional refinement of direct execution. Dictionary uniqueness, selector bounds, exact lengths and entry use are checked before effects. The theorem concerns successful completed transactions in an additive integer application ledger without external calls. Arbitrary token transfers require a different argument because callbacks, fees or intermediate observations may depend on each transfer.

Cost is a separate empirical question. Gas analysis and optimization identifies redundant storage operations and cheaper equivalent execution sequences~\cite{gasol,superopt}. Here compact encoding introduces decoding and validation, while grouping adds overhead when every recipient is unique. A platform's pricing of repeated storage accesses also changes the value of avoiding a write~\cite{eip2929}. We retain the inherited direct executor and independently disable encoding compression and write coalescing. The four variants share logical manifests, authorization checks, compiler settings and event requirements.

On the tested four-node FISCO-BCOS deployment, 480 confirmatory workloads and 48 order/state workloads expose both gains and regressions. At 1024 obligations and 102 distinct recipients, combined execution reduces lifecycle gas by 54.33\% with a flat commitment and 44.93\% with a reconstructed Merkle root; submitted execution-input bytes fall by 41.63\%. Encoding alone increases gas, whereas write coalescing accounts for the main measured benefit. All-unique recipients incur overhead. A conservative client choice, calibrated separately and frozen before confirmation, retains direct execution outside a high-reuse region.

The paper contributes:
\begin{itemize}
\item An execution representation preserving the approved commitment and per-record events while reducing recipient balance updates from $N$ to $K$.
\item A conditional refinement theorem, exact input-size analysis and adversarial checks distinguishing record correspondence from equal net balances.
\item A reproducible four-variant evaluation, including all-unique regressions, recipient-order and prior-state checks, and a separately calibrated execution choice.
\end{itemize}
Synthetic workloads isolate recipient reuse without establishing its frequency in enterprise applications. Four nodes share one host; results concern gas accounting and input length, not independently hosted throughput or loaded-network latency. Section~\ref{sec:related} positions the work against prior techniques; Sections~\ref{sec:protocol}--\ref{sec:security} define the protocol, transformation and conditional guarantees; Section~\ref{sec:eval} evaluates the implementation and its boundaries.

\section{Background and Related Work}
\label{sec:related}
\subsection{Batching and authorization}
iBatch combines general smart-contract invocations and studies batching policies that trade transaction cost against delay~\cite{ibatch}. Hughes et al. study hash-based authorization and preferred batchers for inexpensive metatransactions~\cite{multicall}. Batching authorized invocations is therefore prior art. These works motivate an already batched direct executor as our reference: comparing recipient aggregation only with individual transactions would confound the transformation with lifecycle amortization.

Layer-two protocols amortize or relocate work under different assumptions about on-chain enforcement, participant interaction and data availability~\cite{layer2}. Our construction executes a complete approved manifest atomically in one application contract. It introduces neither a payment channel nor a challenge interval. Safe's owner-and-threshold model illustrates established multiparty authorization~\cite{safe}. Our contract counts distinct authenticated senders rather than aggregating approvals into a cryptographic threshold signature. Application signers and consortium validators have separate roles; neither transaction approval nor consensus alone establishes business legitimacy.

\subsection{Compact payments and recipient reuse}
BatPay uses registered 32-bit account identifiers, compressed recipient lists and aggregated collection with a challenge-based settlement process~\cite{batpay}. Compact identifiers and payment aggregation cannot be claimed as new primitives. Here the dictionary is batch-local, amounts remain full-width, and execution immediately authenticates every original obligation against its approved commitment. The ordered event stream is retained rather than replaced with only net recipient payouts.

TSender provides optimized ERC20 airdrop implementations and discusses their checks~\cite{tsender}. Such transfers call an external token contract, unlike our closed application ledger. Published gas values from that interface are consequently unsuitable as matched controls. Our inherited direct entry point and ablations share the compiler, authorization policy, commitment validation and record-event requirements. Repeated recipients also do not imply duplicate obligations that may be deleted: grouping is an execution witness, and every original position remains independently authenticated and emitted.

\subsection{Gas analysis and execution optimization}
GASPER identifies under-optimized contract patterns~\cite{gasper}; GasChecker scales detection of gas-inefficient bytecode patterns using symbolic execution~\cite{gaschecker}. GASOL combines configurable cost analysis with optimization of storage accesses~\cite{gasol}. These approaches motivate measuring redundant operations rather than inferring execution savings from shorter inputs alone.

Super-optimization searches for cheaper equivalent instruction sequences~\cite{superopt}. Recent neural-guided superoptimization guides this search~\cite{gasngs}, while source-level static optimization removes gas-inefficient programming patterns~\cite{gasstatic}. Our transformation operates at the manifest-representation and application-effect level: a caller supplies a checked grouping witness, and the executor reconstructs the original authorization object. This boundary differs from replacing a bytecode block or source expression. We do not establish superiority over compiler optimization or an implementation combining these techniques.

The distinction between a transaction's gas limit and consumed gas is material to measurement~\cite{gasestimate}. Ethereum state-access pricing changes the treatment of repeated accesses~\cite{eip2929}; fewer balance updates need not have a portable gas value. Our byte formulas describe submitted ABI inputs, whereas measured gas includes decoding, witness validation, accumulation and authentication. Reporting both, with an encoding-only ablation, tests whether input reduction explains the result.

\subsection{Commitments and complete correspondence}
Merkle's hash-tree construction supplies compact authentication~\cite{merkle}. MerkleDistributor binds claims to an index, recipient and amount~\cite{distributor}; OpenZeppelin supplies proof and multiproof routines~\cite{openzeppelin}. Such mechanisms authenticate openings. Complete manifest execution additionally needs count, position, single use and atomic-effect constraints. Membership alone cannot establish that every approved obligation was processed once.

Della Monica et al. compare verification protocols for copyright management, including a Merkle-root approach~\cite{copyright}. Their application illustrates the tradeoff between verification representation and on-chain work. Here the contract already receives every record, making a flat digest and full-root reconstruction appropriate controls. Independent paths expose repeated verification work, while multiproofs for partial openings address a different input-availability question.

Serialization is part of the authenticated specification. Solidity's ABI defines typed values, offsets and dynamic arrays~\cite{solidityabi}. We specify types, indices, domain separation, padding and the recorded client-input convention so that an independent decoder can recover the same authorization object. Input savings are measured against that actual baseline encoding.

\subsection{Correctness and verification evidence}
Attack taxonomies identify departures from intended contract policy~\cite{atzei}. Oyente uses symbolic execution for vulnerability analysis~\cite{oyente}; Securify reasons about contract behaviors using semantic patterns~\cite{securify}; ZEUS addresses safety through automated analysis~\cite{zeus}. Avoiding known vulnerability patterns does not alone establish application-specific completeness.

Formal EVM semantics supply foundations for execution reasoning~\cite{evmsemantics,kevm}. VerX targets functional safety across transactions~\cite{verx}, and VeriSol studies conformance to workflow state machines and access-control policies~\cite{verisol}. This literature motivates separating the specification of retained effects from the assurance supplied by an implementation check. Our proofs rely on binding commitments, authenticated senders, checked arithmetic and finalized atomic execution, and have not been mechanized in these frameworks.

ContractFuzzer uses ABI-based fuzzing and runtime observations~\cite{contractfuzzer}; sFuzz uses adaptive fuzzing to explore contract behavior~\cite{sfuzz}. Our finite adversarial cases are targeted checks, not campaigns run with either tool. They test specified outcomes for malformed witnesses, substitution and replay without claiming exhaustive coverage. The equivalence argument follows the refinement viewpoint of relating implementation behavior to a higher-level specification~\cite{refinement}; its observations are completed ledger transitions and ordered event payloads.

\subsection{Permissioned execution and measurement}
Fabric separates components of permissioned transaction processing~\cite{fabric}. BlockchainDB places a database abstraction above blockchain storage~\cite{blockchaindb}. FastFabric modifies processing architecture~\cite{fastfabric}, and StreamChain revisits blocks to reduce latency~\cite{streamchain}. Their system-level performance improvements operate at different layers from our application-level transformation. Throughput or latency gains cannot be inferred from lower settlement gas.

Concurrency supplies a further independent optimization dimension. Dickerson et al. add concurrency to smart contracts~\cite{concurrency}, while ParBlockchain exploits transaction parallelism under contention~\cite{parblockchain}. Our experiment uses serial execution and changes neither scheduling nor consensus. Fewer balance updates within one transaction are distinguished from more concurrent transactions across a network.

BLOCKBENCH studies private blockchains through multiple workloads and metrics~\cite{blockbench}; Thakkar et al. examine the effects of configuration and processing bottlenecks in Fabric~\cite{fabricperf}. Overviews of blockchain security and contract platforms reinforce the need to state deployment and trust boundaries~\cite{guosurvey,scsurvey}. We report receipt-level gas on a specified FISCO-BCOS deployment with one shared host and synthetic reuse factors, rather than a general capacity result.

Benchmarking studies distinguish repeatable measurements from misleading conclusions. Mytkowicz et al. demonstrate sensitivity to experimental conditions~\cite{wrongdata}; Kalibera and Jones discuss repetition and uncertainty~\cite{kalibera}; Fleming and Wallace examine aggregate benchmark summaries~\cite{benchstats}. We pair variants on identical seeds, separate calibration from confirmation and report every tested reuse cell. The selector's equally weighted average describes the designed matrix, not production frequencies.

Prior work thus supplies batching, compact identifiers, commitments, optimization and verification techniques. The construction evaluated here checks their use at an established authorization boundary: reconstruct every approved position, coalesce additive balance writes and preserve ordered audit events. Matched ablations and the adverse reuse region establish when this construction helps in the tested implementation.

\section{System Model and Protocol}
\label{sec:protocol}
\subsection{Problem and execution boundary}
A manifest producer prepares obligations, a registered signer set $S$ with $|S|=m$ reviews them, and a designated executor $u_{\mathrm{exec}}$ submits settlement. The policy requires $t$ distinct approvals, $1\leq t\leq m$. The producer and executor may be faulty. An honest signer obtains the complete manifest and checks its commitment, declared metadata and business meaning before approving. Proposal creation does not itself count as approval.

The problem is to authorize one ordered manifest and retain either all of its application-ledger effects or none. Membership of some submitted records is insufficient: every approved position must be processed once in a successful execution. We distinguish this completeness requirement from eventual execution, which depends on data availability, executor cooperation and inclusion before expiry.

The contract maintains a treasury $T$ and balances $B(a)$ in integer application units. Initially $B(a)=0$ and $T=T_0\leq U$, where $U=2^{256}-1$. Amounts use checked \texttt{uint256} arithmetic. Repeated recipients are valid because separate obligations may share an address. There are no external asset calls; correctness of a token or banking adapter is outside this execution boundary.

\begin{figure*}[t]
\centering
\includegraphics[width=.77\textwidth]{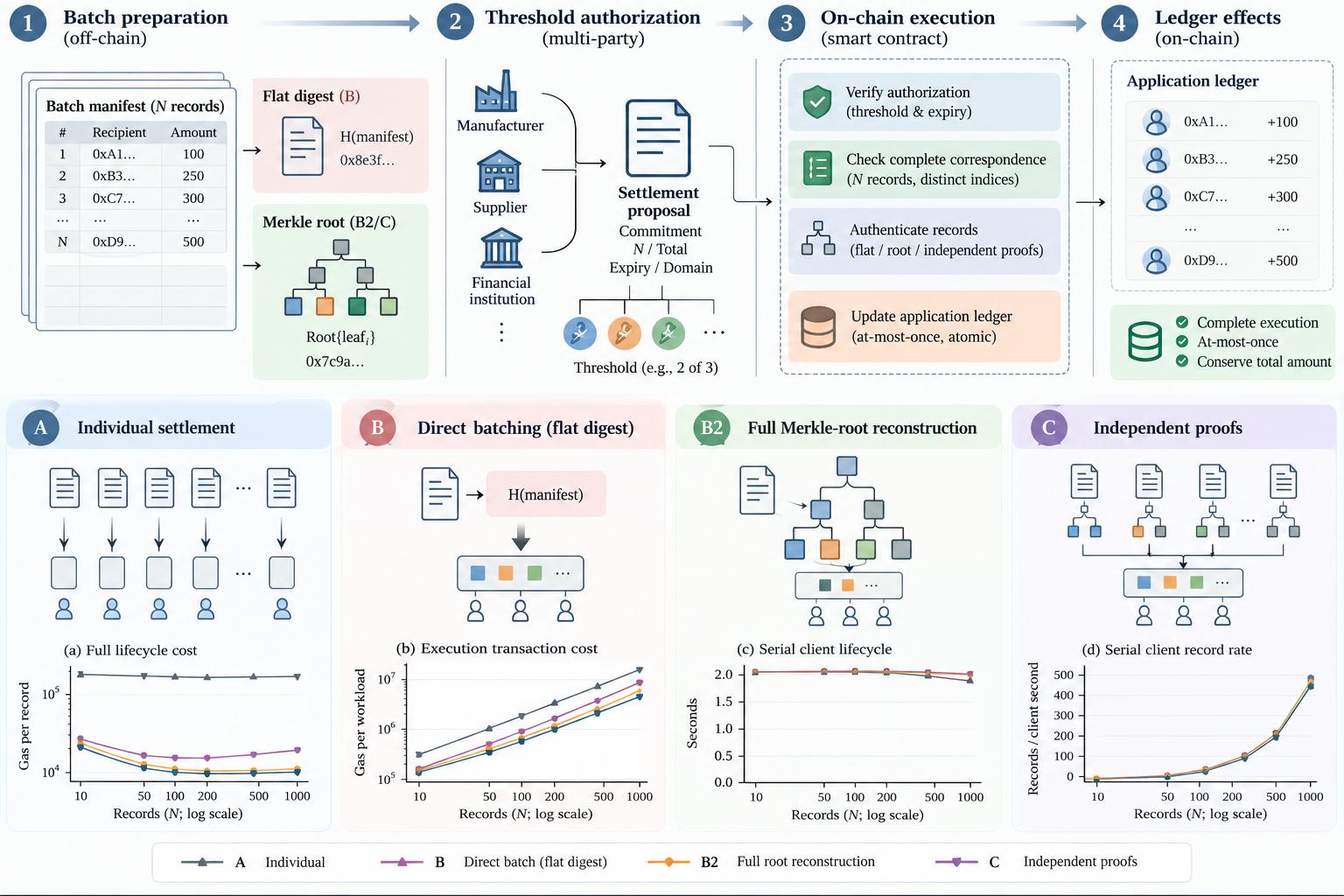}
\caption{Authorized settlement workflow and the preceding control schemes. The upper part shows batch preparation, threshold authorization, execution checks and ledger effects. The lower part contrasts individual settlement (A), flat batching (B), full-root reconstruction (B2) and independent proofs (C). Fig.~\ref{fig:baseline} reports the quantitative gas comparison for these reference schemes.}
\label{fig:workflow}
\end{figure*}

\subsection{Canonical manifest and authentication}
A manifest is an ordered sequence
\begin{equation}
M=((a_0,v_0),\ldots,(a_{N-1},v_{N-1})),\quad N>0.
\label{eq:manifest}
\end{equation}
It is well formed if every $a_i\neq 0$, every $v_i>0$, and $V(M)=\sum_{i=0}^{N-1}v_i\leq U$. Its index $i$ is derived from array position, never supplied independently by the executor. Batch identifier $b$ is unique within a deployment. Domain $D$ hashes the protocol version, the explicitly configured network/group and ledger namespace, and the deployed contract address. Correct namespace configuration is an assumption; it is not inferred automatically from chain identity.

Write $\Hash$ for Keccak-256 and $\ABI$ for encoding with fixed Solidity ABI types~\cite{solidityabi}. Standardized SHA3-256 is not interchangeable with Keccak-256. Indexed leaves and sorted internal nodes are
\begin{align}
L_i&=\Hash(\mathtt{0x00}\parallel\ABI(D,b,i,a_i,v_i)),\label{eq:leaf}\\
P(x,y)&=\Hash(\mathtt{0x01}\parallel\min(x,y)\parallel\max(x,y)).
\label{eq:parent}
\end{align}
The leaf fields use \texttt{bytes32}, \texttt{uint256}, \texttt{uint256}, \texttt{address} and \texttt{uint256}; parent sorting compares unsigned 32-byte values. Prefixes distinguish the 161-byte leaf preimage from the 65-byte parent preimage.

Let $h=\ceil{\log_2N}$ and $p=2^h$. The padding and reduction rules are explicit:
\begin{align}
z_j^{(0)}&=L_{\min(j,N-1)},&&0\leq j<p,\label{eq:padding}\\
z_j^{(\ell+1)}&=P(z_{2j}^{(\ell)},z_{2j+1}^{(\ell)}),
&&0\leq j<p/2^{\ell+1},\label{eq:reduce}\\
R(M)&=z_0^{(h)}.&&\label{eq:root}
\end{align}
For $N=1$, $h=0$ and $R=L_0$. Padded copies are tree elements, not additional executable positions. Sorted hashing removes path-direction bits; the index inside each leaf, rather than a left/right path label, binds an obligation to its manifest position.

The flat alternative commits to the complete arrays:
\begin{equation}
Q(M)=\Hash\bigl(\ABI(D,b,\boldsymbol a,\boldsymbol v)\bigr).
\label{eq:flat}
\end{equation}
Mode \scheme{B} uses $Q$; \scheme{B2} and \scheme{C} use $R$. The mode is immutable at deployment. For a path $\pi_i=(s_{i,0},\ldots,s_{i,h-1})$, define
\begin{equation}
y_{i,0}=L_i,\qquad y_{i,\ell+1}=P(y_{i,\ell},s_{i,\ell}).
\label{eq:path}
\end{equation}
For compactness let $\mathcal P$ denote exact path correspondence:
\begin{equation}
\mathcal P\equiv |\boldsymbol\pi|=N\ \land\
\bigwedge_{i=0}^{N-1} (|\pi_i|=h\land y_{i,h}=c).
\label{eq:paths}
\end{equation}
The authentication predicate is
\begin{equation}
\mathcal A_X=
\begin{cases}
Q(M)=c\ \land\ |\boldsymbol\pi|=0,&X=\scheme{B},\\
R(M)=c\ \land\ |\boldsymbol\pi|=0,&X=\scheme{B2},\\
\mathcal P,&X=\scheme{C}.
\end{cases}
\label{eq:auth}
\end{equation}
Thus reconstruction and independent paths verify the same approved Merkle root, with different redundant work.

\subsection{State and authorized transitions}
Represent settlement state as
\begin{equation}
\Sigma=(T,B,\Pi,\mathcal S,E).
\label{eq:state}
\end{equation}
Here $\Pi_b=(c_b,N_b,V_b,e_b)$ is immutable proposal metadata, or $\bot$ if absent; $\mathcal S_b\subseteq S$ is its approver set; and $E_b\in\{0,1\}$ is its completion flag. The implementation stores approval membership and a counter rather than enumerating a set. Table~\ref{tab:transitions} gives the transition guards; $\tau$ denotes the chain timestamp and $u$ the authenticated caller.

\begin{table}[t]
\caption{Lifecycle transitions. Unmentioned state is unchanged.}
\label{tab:transitions}
\centering
\footnotesize
\begin{tabular}{@{}p{.16\columnwidth}p{.78\columnwidth}@{}}
\toprule
Operation & Guard and retained effect\\
\midrule
Propose & $u\in S$, $\Pi_b=\bot$, $c\neq0$, $N,V>0$, $e>\tau$.
Set $\Pi_b=(c,N,V,e)$, $\mathcal S_b=\varnothing$, $E_b=0$.\\[3pt]
Approve & $\Pi_b\neq\bot$, $E_b=0$, $\tau\leq e_b$,
$u\in S\setminus\mathcal S_b$.
Set $\mathcal S_b\leftarrow\mathcal S_b\cup\{u\}$.\\[3pt]
Execute & Require $\Gamma_X$ in~\eqref{eq:guard}.
Apply~\eqref{eq:effects} atomically.\\
\bottomrule
\end{tabular}
\end{table}

There is no replacement or deletion transition for $\Pi_b$. Correcting a proposal requires a new identifier and new approvals. Approval remains possible after reaching $t$ until execution or expiry, so the number of approvals may lie between $t$ and $m$.

Let $\mathcal W(M,\Pi_b,T)$ require well-formed records, both array lengths equal to $N_b$, $V(M)=V_b$, and $T\geq V_b$. Execution is enabled by
\begin{equation}
\begin{split}
\Gamma_X\equiv{}&
\Pi_b\neq\bot\ \land\ u=u_{\mathrm{exec}}\ \land\ E_b=0\\
&{}\land\ |\mathcal S_b|\geq t\ \land\ \tau\leq e_b\\
&{}\land\ \mathcal W(M,\Pi_b,T)\ \land\ \mathcal A_X .
\end{split}
\label{eq:guard}
\end{equation}
The transaction must also finish within the platform's gas, memory and checked-arithmetic limits. A mathematical predicate being true does not guarantee that an arbitrarily large batch is executable.

For each address define its aggregate obligation
\begin{equation}
\Delta_M(a)=\sum_{\{i:a_i=a\}}v_i.
\label{eq:delta}
\end{equation}
The successful transition is
\begin{equation}
\begin{aligned}
T'&=T-V_b,\qquad E'_b=1,\\
B'(a)&=B(a)+\Delta_M(a).
\end{aligned}
\label{eq:effects}
\end{equation}
All proposal and approval state, and other batches' flags, remain unchanged. Any rejection or runtime failure gives $\Sigma'=\Sigma$ for this application state. This does not assert that transaction fees or chain metadata are unchanged.

\subsection{Execution procedure}
Algorithm~\ref{alg:settle} implements the transition. Authentication is selected once by the deployment mode. \scheme{B2} reduces the padded leaf array in place, whereas \scheme{C} folds each supplied path using~\eqref{eq:path}. Neither mode trusts a caller-provided record index. The contract retains the completion flag, debit, credits and identical per-record and completion events in one transaction.

\begin{algorithm}[t]
\caption{Complete authorized settlement}
\label{alg:settle}
\begin{algorithmic}[1]
\Require Batch $b$, arrays $\boldsymbol a,\boldsymbol v$, paths $\boldsymbol\pi$
\State Load $\Pi_b=(c,N,V,e)$; require proposal exists
\State Require $u=u_{\mathrm{exec}}$, $E_b=0$, $\tau\leq e$
\State Require $|\mathcal S_b|\geq t$
\State Require $|\boldsymbol a|=|\boldsymbol v|=N$
\State $s\gets0$
\For{$i=0,\ldots,N-1$}
\State Require $a_i\neq0$ and $v_i>0$; $s\gets s+v_i$
\EndFor
\State Require $s=V$ and $T\geq V$
\State Require $\mathcal A_X(M,b,D,c,\boldsymbol\pi)$
\State $E_b\gets1$; $T\gets T-V$
\For{$i=0,\ldots,N-1$}
\State $B(a_i)\gets B(a_i)+v_i$; emit record event
\EndFor
\State Emit completion event
\Statex \textit{All arithmetic is checked; any failure reverts all effects.}
\end{algorithmic}
\end{algorithm}

The pseudocode separates validation from effects for clarity. The Solidity implementation combines record validation with Merkle hashing in the first loop, then checks the sum and treasury; the predicates and retained effects are the same. No external call can interleave an additional settlement within these updates.

\section{Execution with Recipient Aggregation}
\label{sec:factoring}
\subsection{The authorization-preserving transformation}
An approved manifest may contain many obligations to the same recipient. Direct execution then retransmits that address and updates its balance repeatedly. Summing these obligations before approval produces a different object: the count, record positions and commitment change. Summing them after approval and verifying only net balances is also insufficient. Two amounts assigned to different positions of the same recipient can be swapped without changing that recipient's final balance.

We instead change the execution representation while keeping the approved $M$, its count $N$, commitment $c$, and ordered events unchanged. Let
\begin{equation}
\begin{gathered}
\boldsymbol d=(d_0,\ldots,d_{K-1}),\quad 0<d_0<\cdots<d_{K-1},\\
1\leq K\leq\min(N,2^{16}).
\end{gathered}
\label{eq:dictionary}
\end{equation}
be a batch-local recipient dictionary sorted by unsigned address value. Each original position has a two-byte, big-endian selector $q_i<K$. The witness supplies $(\boldsymbol d,\boldsymbol q,\boldsymbol v)$ and decodes to
\begin{equation}
\widehat M=((d_{q_0},v_0),\ldots,(d_{q_{N-1}},v_{N-1})).
\label{eq:decode}
\end{equation}
Selectors occupy exactly $2N$ bytes, amounts remain full-width positive integers, and every dictionary entry must be used. No persistent account registry is required.

The contract computes the original flat commitment or indexed Merkle leaves from $\widehat M$. It never authenticates only a vector of net credits. The producer and signers can therefore keep the same manifest and proposal; the authorized executor chooses the representation after approval, while the commitment mode remains fixed. A malformed representation cannot alter the approved semantics because it must open the same commitment. The sorted dictionary is also a linear-time checkable grouping witness: uniqueness is checked in $O(K)$ and selectors in $O(N)$, avoiding an on-chain search for duplicate recipients.

\subsection{Coalesced effects with record-level auditability}
During decoding, accumulate
\begin{equation}
C_j=\sum_{\{i:q_i=j\}}v_i,\qquad 0\leq j<K.
\label{eq:credits}
\end{equation}
Dictionary order, selector range and $C_j>0$ checks establish that the dictionary has exactly the used distinct recipients. Authentication, total, funds, threshold and expiry checks precede retained effects. After setting the completion flag and debiting $V$, the contract emits the original $N$ record events in index order, credits $B(d_j)$ by $C_j$ once per dictionary entry, and emits completion. There is no external call between these operations.

\begin{algorithm}[t]
\caption{Decode, authenticate and coalesce}
\label{alg:coalesce}
\begin{algorithmic}[1]
\Require Approved $b$, dictionary $\boldsymbol d$, selector bytes $\boldsymbol q$, amounts $\boldsymbol v$
\State Check caller, proposal, threshold, expiry and unused flag
\State Require~\eqref{eq:dictionary}, $|\boldsymbol q|_{\mathrm{bytes}}=2N$, $|\boldsymbol v|=N$
\State Initialize $C_0,\ldots,C_{K-1}\gets0$
\For{$i=0,\ldots,N-1$}
\State Decode $q_i$; require $q_i<K$ and $v_i>0$
\State $\widehat a_i\gets d_{q_i}$; $C_{q_i}\gets C_{q_i}+v_i$
\EndFor
\State Require every $C_j>0$, $\sum_i v_i=V$ and $T\geq V$
\State Authenticate $(\widehat{\boldsymbol a},\boldsymbol v)$ against $c$
\State $E_b\gets1$; $T\gets T-V$
\For{$i=0,\ldots,N-1$}
\State Emit original record $(b,i,\widehat a_i,v_i)$
\EndFor
\For{$j=0,\ldots,K-1$}
\State $B(d_j)\gets B(d_j)+C_j$
\EndFor
\State Emit completion; revert all effects on any failure
\end{algorithmic}
\end{algorithm}

Theorem~\ref{thm:refinement} in Section~\ref{sec:security} establishes that this transformation preserves the approved ledger transition and ordered event payloads. It compares completed executions within the no-external-call boundary.

\subsection{Work and data-volume consequences}
Direct execution performs $N$ recipient balance updates; the combined method performs $K$. Authentication and the $N$ record events remain linear in $N$. The method does not obtain its savings by discarding obligations or their audit records. Decoding and accumulation require $O(N+K)$ work and $O(N+K)$ auxiliary memory in this implementation, in addition to the selected authentication routine.

The alternative call has six arguments: batch, optional full recipient array, amounts, dictionary, selector bytes and variant. Using Solidity's ABI layout~\cite{solidityabi}, its canonical length with an empty full-recipient array is
\begin{equation}
W_{\mathrm{combined}}=324+32N+32K+32\ceil{N/16}.
\label{eq:factoredbytes}
\end{equation}
This includes the selector, six head words, four dynamic length words and padded selector bytes. The inherited direct call has a different four-argument signature; the recorded client encoding uses $W_{\mathrm{direct}}=260+64N$ bytes. Its empty nested proof array contains an extra zero word relative to canonical ABI encoding. Consequently the observed reduction is
\begin{equation}
W_{\mathrm{direct}}-W_{\mathrm{combined}}
=32(N-K)-32\ceil{N/16}-64.
\label{eq:bytesaving}
\end{equation}
The encoding-only ablation has the same size as the combined method. The write-only ablation also supplies the original recipient array, adding $32N$ bytes, and checks every address against its selector.

Fewer bytes need not mean less gas: dictionary validation, decoding and accumulation add execution work. Savings require the avoided cost of $N-K$ balance updates to exceed this additional work. We measure the net effect through matched variants instead of assuming a portable storage-write price. In particular, a gas schedule that makes repeated writes inexpensive may offer much less benefit.

\subsection{A conservative execution choice}
The experiment evaluates a fixed client rule: use combined execution when $N\geq64$ and $2K\leq N$; otherwise use inherited direct execution. The rule was frozen after a separate calibration and before the confirmatory matrix. It selects a conservative subset of the observed beneficial region, requires no extra approval transaction, and is not proposed as a new learning algorithm or a universally optimal policy.

We report the combined method even outside the selected region, including all-unique recipients. This exposes regressions that an always-compress policy would incur. The conservative selector's results are computed by applying its frozen rule to measured matched executions; they are not a second independent set of chain trials.

\section{Conditional Correctness and Security}
\label{sec:security}
\subsection{Adversary and claim}
An adversary may control the producer or executor, reorder or modify transaction inputs, withhold data, and compromise fewer than $t$ signer identities during a batch lifecycle. We assume authenticated transaction senders, collision resistance of Keccak-256 for the specified encodings, and finalized atomic execution under the ledger's consensus assumptions. Honest signers approve only a well-formed manifest after checking $c$, $N$, $V$, $b$, $D$ and the deadline against their intended decision. The cumulative compromise bound matters: sequential compromise of $t$ distinct accounts would defeat it.

Fix an honestly reviewed manifest $M^\star$ for a proposal. A correspondence violation is a successful execution with $M\neq M^\star$, including substitution, omission or reordering at any position. The following arguments reduce such a violation to a failed assumption or an implementation departure from the specified transitions. They are conditional proofs of application properties, not a new cryptographic security construction.

\begin{lemma}[Indexed commitment binding]
\label{lem:binding}
For a fixed $D$, $b$ and approved count $N$, an accepted opening under~\eqref{eq:auth} corresponds to $M^\star$, unless a hash collision is found.
\end{lemma}
\emph{Proof.}
For \scheme{B}, ABI encoding with the specified types is unambiguous. Different ordered arrays give different preimages in~\eqref{eq:flat}, so equal digests imply a collision.

For the Merkle modes, consider an accepted leaf and its length-$h$ path. If the root agrees with the canonical tree but a parent has a different unordered child pair, the different prefixed preimages in~\eqref{eq:parent} have the same hash. In the absence of such a collision, descending from the root shows that the accepted leaf equals one of the canonical padded leaves. Leaf/parent domain separation excludes interpreting an internal-node preimage as a record preimage. At $h=0$ this argument reduces directly to equality of the single leaf.

Equality to a canonical leaf implies equality of $(D,b,i,a_i,v_i)$ unless~\eqref{eq:leaf} collides. Since the contract derives $i$, the matching genuine record must be $i$. Padded copies only repeat the tuple with index $N-1$. \scheme{C} applies this argument separately for every $i<N$. \scheme{B2}'s reconstructed tree supplies an implicit path for every computed leaf, so the same argument applies. Equal array lengths and agreement at all $N$ positions give $M=M^\star$. Sorted parents do not prove physical tree position; the encoded index supplies the required record correspondence. \hfill$\square$

\begin{lemma}[Distinct authorization]
\label{lem:approval}
A successful execution has at least $t$ distinct registered approvals for the same immutable proposal. With fewer than $t$ compromised identities, at least one is an honest approval.
\end{lemma}
\emph{Proof.}
Initially $\mathcal S_b=\varnothing$. The approval transition adds only an authenticated member of $S\setminus\mathcal S_b$. Induction over approvals gives $\mathcal S_b\subseteq S$ with no duplicate count. The execution guard requires $|\mathcal S_b|\geq t$. Immutability of $\Pi_b$ ensures that earlier approvals cannot be redirected to replacement metadata. Fewer than $t$ compromised identities cannot constitute this set without an honest member. \hfill$\square$

\begin{theorem}[Complete, authorized, single-use settlement]
\label{thm:correctness}
Under the stated assumptions and transitions, every successful execution of $b$ applies~\eqref{eq:effects} for its honestly reviewed manifest, processes each approved position once, and precludes another successful execution of $b$.
\end{theorem}
\emph{Proof.}
Lemma~\ref{lem:approval} yields an honest approval of the immutable proposal and thus a reviewed $M^\star$. Lemma~\ref{lem:binding}, together with $\mathcal W$, establishes the complete ordered input and its declared total. The effect loop visits each index in $\{0,\ldots,N-1\}$ once. Repeated recipient addresses receive the sum in~\eqref{eq:delta}, without creating additional positions.

Atomic execution retains all updates in~\eqref{eq:effects} or none. A successful transition sets $E_b=1$; every subsequent execution requires $E_b=0$ and therefore fails. A reverted attempt does not set the flag or consume part of the batch. These facts establish complete effects and at-most-once success, without claiming eventual execution. \hfill$\square$

\begin{proposition}[Trace-level ledger conservation]
\label{prop:conservation}
For every reachable application state,
\begin{equation}
T+\sum_a B(a)=T_0,\qquad T\geq0,\quad B(a)\geq0 .
\label{eq:conservation}
\end{equation}
The sum is over addresses with nonzero balances.
\end{proposition}
\emph{Proof.}
The initial state satisfies~\eqref{eq:conservation}. Proposal and approval transitions do not change balances. A successful execution subtracts $V_b$ from $T$ and adds
\begin{equation}
\sum_a\Delta_M(a)=\sum_{i=0}^{N-1}v_i=V_b
\label{eq:sumdelta}
\end{equation}
to balances. Sufficient treasury and positive amounts preserve nonnegativity. Rejected transactions retain the prior state. Induction over the transaction trace proves the invariant. In this closed ledger, every reachable individual balance is at most $T_0\leq U$; checked arithmetic additionally rejects invalid attempted transitions. The claim excludes external payment assets and gas accounting. \hfill$\square$

\subsection{Why membership and totals are insufficient}
The index requirement is substantive. Consider two distinct recipients with equal amounts, $M^\star=((a,x),(a',x))$, $a\neq a'$. In an otherwise similar scheme whose leaves omit $i$, submitting $(a,x)$ twice with the same valid membership proof preserves $N=2$ and total $2x$. Every membership check passes, yet the second obligation is missing. Count and total validation alone therefore do not establish completeness.

In our encoding, the second iteration recomputes the leaf with $i=1$. A proof for $(0,a,x)$ cannot authenticate $(1,a,x)$ against the approved tree without a conflicting opening. This counterexample motivates the combination of indexed leaves, exact count and atomic effects; no one of those checks substitutes for all the others.

\subsection{Equivalence of grouped execution}
The argument relates an alternative implementation to the same observable application specification in the refinement sense~\cite{refinement}. The observations retained here are final ledger state and ordered event payloads; internal writes and gas are excluded.

\begin{theorem}[Authorization and audit preservation]
\label{thm:refinement}
Under Lemma~\ref{lem:binding} and the execution assumptions, successful dictionary execution preserves the treasury, balances, completion flag and ordered event payloads of direct execution of the approved manifest from the same application state.
\end{theorem}
\emph{Proof.}
Authentication gives $\widehat M=M^\star$. Strict dictionary ordering makes each recipient occur in exactly one dictionary position, and valid selectors assign each manifest position to exactly one such recipient. Thus
\begin{equation}
C_j=\Delta_{M^\star}(d_j),\qquad \sum_j C_j=V.
\label{eq:creditrefinement}
\end{equation}
The grouped credits equal the direct effects in~\eqref{eq:effects}, including when one recipient occurs at several positions. The treasury debit and completion flag are identical. The event loop emits the same tuple at every original index, followed by the same completion payload. With no interleaved external calls, the order of internal balance writes is not observable through this interface; atomic rollback handles failure. Proposal and approval state are unchanged. \hfill$\square$

The theorem excludes gas, transaction bytes, execution traces and transaction hashes, which intentionally differ. It does not justify applying the transformation to arbitrary token contracts with callbacks, per-transfer fees or intermediate-state observers. At the same gas budget, one representation may succeed while another runs out of gas; the theorem compares successful completed transitions.

\subsection{Safety and progress boundaries}
Domain and batch identifiers bind authentication to a deployment and proposal. A root approved by a corrupt threshold can still encode economically invalid data, and honest review cannot be inferred from a transaction receipt. Business-level duplicate invoices across different identifiers require reconciliation outside this protocol.

The safety theorem holds even when the executor stalls. Progress additionally requires an available complete manifest, enough timely approvals, treasury funds, a cooperative executor, and chain inclusion and sufficient execution resources before $e_b$. The threshold alone implies none of these conditions. The implementation fixes its signer policy at deployment; rotation would require an explicit policy epoch. Chunked execution would require consumed-index state and a different completeness invariant. The proofs above have not been machine checked; the finite adversarial tests in Section~\ref{sec:eval} provide separate implementation evidence.

\section{Implementation and Evaluation}
\label{sec:eval}
Our evaluation addresses four questions: how much aggregation saves beyond an already batched baseline; which mechanism produces that saving; where it regresses; and whether recipient order or prior balances change the result.

\begin{figure*}[t]
\centering
\includegraphics[width=\textwidth]{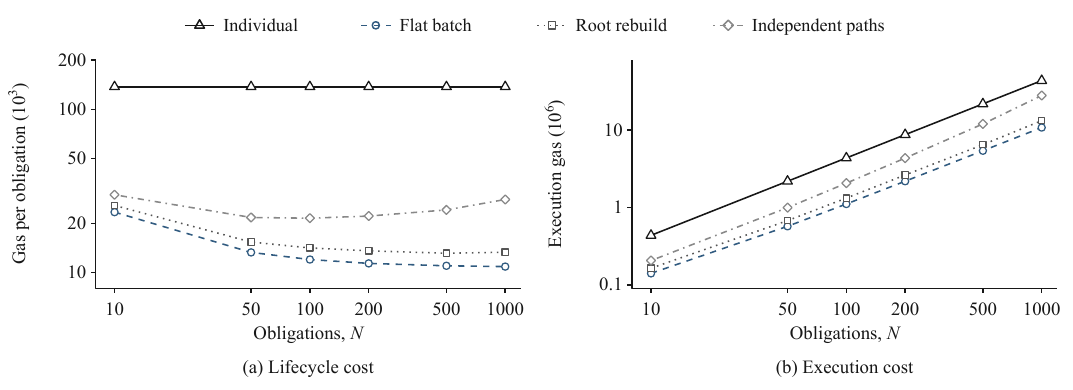}
\caption{Preceding control study with distinct recipients, shown separately from the new reuse experiments. (a) Lifecycle gas per record exposes transaction-lifecycle amortization. (b) Execution gas separates authentication overhead. Both axes in each panel use logarithmic scales. Points are means with 95\% Student-$t$ intervals from 30 repetitions per cell; intervals are often smaller than markers. Individual settlement sums actual individual lifecycles.}
\label{fig:baseline}
\end{figure*}

\subsection{Implementation and matched controls}
The Solidity extension inherits the authorization contract and retains its direct execution entry point. The additional entry point implements Algorithm~\ref{alg:coalesce} with three variants: encoding only, writes only and combined. Encoding-only execution still computes recipient sums to validate dictionary use, but retains per-record balance updates. Writes-only execution retains the full recipient array and verifies its equality to the grouping witness. Every variant retains commitment verification, threshold checks and ordered record events.

Both flat and reconstructed-root modes use the domain, index encoding and padding rules in Section~\ref{sec:protocol}. Solidity 0.8.19 compiled the contract via IR with 200 optimizer runs and the Paris EVM target. The official Python SDK~\cite{sdk} submitted transactions using independent experimental accounts. These identities do not model organizational key custody or human review. Source, bytecode, ABI, workload seeds and raw receipts are retained.

\subsection{Experimental design and evidence}
Four FISCO-BCOS 3.7.3 nodes~\cite{fisco} ran PBFT~\cite{pbft} on one Ubuntu 24.04 WSL2 host. The deployment used ECDSA mode, serial execution, a 500\,ms minimum sealing interval and a $3\times10^9$ transaction gas limit. The shared host exposed an Intel Core i5-14600KF, 20 logical CPUs and 7.66\,GiB memory. Connections were loopback. These are real chain executions on one host, not independent-host capacity measurements.

Table~\ref{tab:design} separates exploratory and confirmatory evidence. After a 16-workload pilot, calibration used $N=1000$, four reuse fractions, both commitments and all four variants. The client rule was then frozen with its timestamp and calibration hash. Pilot and calibration observations are excluded from confirmatory statistics.

\begin{table}[t]
\caption{New experimental evidence. Counts are workloads except for the final row, which counts test cases.}
\label{tab:design}
\centering\footnotesize
\setlength{\tabcolsep}{3pt}
\begin{tabular}{@{}l r p{.52\columnwidth}@{}}
\toprule
Stage & Count & Role\\
\midrule
Pilot &16& Feasibility and implementation checks\\
Calibration &32& Freeze the execution-choice rule\\
Confirmation &480& $3$ sizes $\times$ $4$ reuse levels $\times$ $2$ modes $\times$ $4$ variants $\times$ $5$ seeds\\
Robustness &48& $2$ orders $\times$ $2$ balance states $\times$ $2$ modes $\times$ $2$ variants $\times$ $3$ seeds\\
Security/boundary &86& Specified acceptance and rejection cases\\
\bottomrule
\end{tabular}
\end{table}

Confirmation used $N\in\{64,256,1024\}$ and $K=\operatorname{round}(Nf)$ for $f\in\{0.1,0.5,0.75,1\}$. Five matched seeds per cell yielded 480 workloads. Each manifest contained exactly $K$ distinct nonzero recipients, assigned cyclically and shuffled. Amounts were positive pseudorandom integers in $[1,10^9]$. The seeds and sizes differed from calibration. Trial order was randomized and each trial used a fresh contract.

Each lifecycle comprised proposal, two distinct approvals and execution, submitted serially with receipt waiting. Deployment was excluded. The driver checked every recipient balance, treasury, completion flag and ordered event payload. A separate validator decoded actual transaction inputs without SDK ABI routines, reconstructed commitments and reconciled gas totals. Across confirmation and robustness, it checked 2,112 lifecycle receipts, 528 commitments and 227,856 event payloads. All 528 execution-input lengths matched the exact ABI formulas.

Following the distinction between repetitions and independent experimental conditions~\cite{kalibera,wrongdata}, plots report means and two-sided 95\% Student-$t$ intervals; relative comparisons use paired reductions against the same-seed direct execution. Intervals describe workload repetitions on one deployment, not independent infrastructures. Fixed-size gas measurements often have no variation or intervals smaller than plotted markers. Gas is platform accounting, not a monetary fee. ABI bytes denote submitted function inputs, not measured network traffic.

\begin{figure*}[t]
\centering
\includegraphics[width=\textwidth]{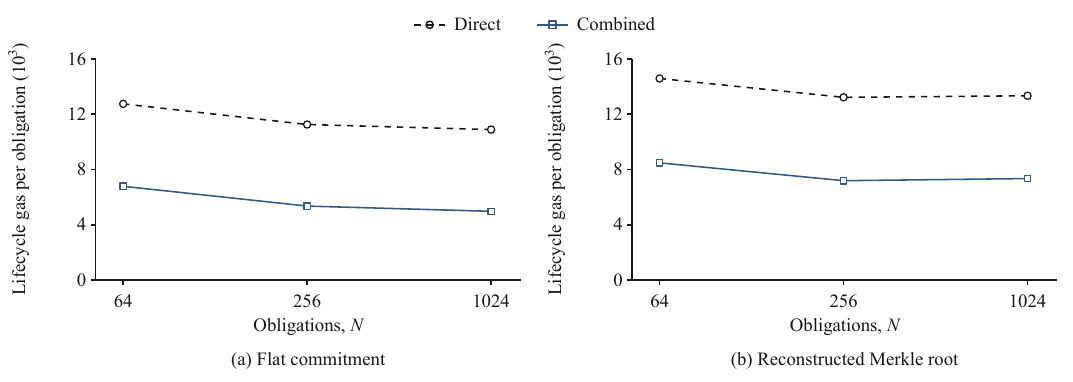}
\caption{Absolute lifecycle cost of direct and combined execution at $K=\operatorname{round}(0.1N)$, giving $K=6,26,102$. Each point is the mean gas per original obligation over five matched seeds, with a 95\% interval; intervals are smaller than markers. The horizontal axis is logarithmic. Both representations authenticate and emit all $N$ original records.}
\label{fig:mainresult}
\end{figure*}

\subsection{Establishing an already efficient baseline}

The preceding study compared individual settlement, flat batching, full-root reconstruction and independent Merkle paths. It comprised 810 workloads and 225,720 reconciled lifecycle receipts; its summaries remain in the artifact. Fig.~\ref{fig:baseline} provides this comparison to explain the baseline choice, without merging its unique-recipient workloads into the new matrix.

At $N=1000$, flat batching used 10,871,518 lifecycle gas versus 137,382,000 for individual settlement, a 92.09\% reduction. Independent paths cost 110.43\% more than full-root reconstruction. Thus the new evaluation uses the already efficient flat and reconstructed-root executors. It does not attribute the earlier lifecycle-amortization benefit to recipient aggregation. Individual settlement used a different concurrent driver, so we do not compare its latency with serial batch execution.

\subsection{RQ1: Savings beyond direct batching}

Combined execution reduced absolute lifecycle gas per obligation across all three sizes in the high-reuse setting (Fig.~\ref{fig:mainresult}). At $N=1024$ and $K=102$, the paired reduction was 54.33\% for flat commitments and 44.93\% for reconstructed Merkle roots. Execution-input length fell from 65,796 to 38,404 bytes, a 41.63\% reduction. Both comparisons retained the approved count and all 1024 record events.

The absolute-cost view complements percentage reductions: the reference already shares proposal and approval costs across the batch. The new saving therefore concerns the execution representation after batching. Merkle-root authentication remains part of the total cost and is unchanged by coalescing recipient writes.

\subsection{RQ2: Encoding versus write coalescing}
\begin{figure*}[t]
\centering
\includegraphics[width=\textwidth]{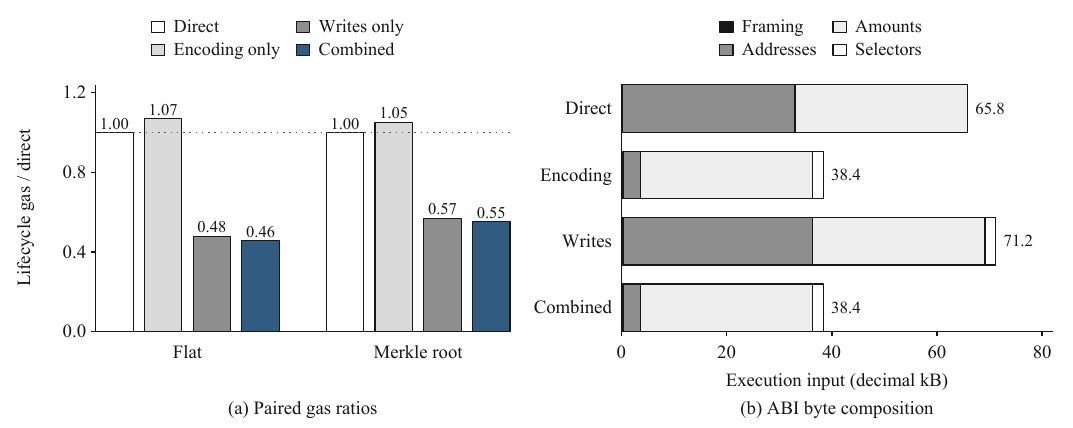}
\caption{Mechanism ablation at $N=1024$, $K=102$. (a) Mean paired lifecycle-gas ratios to direct execution; lower is better. Error bars are 95\% intervals over five matched seeds. (b) Exact ABI components, checked against every corresponding measured call; totals are decimal kB. Address bytes include the grouping dictionary and, for writes only, the retained recipient array. Byte decomposition is not an opcode-level gas attribution.}
\label{fig:ablation}
\end{figure*}

\begin{figure*}[t]
\centering
\includegraphics[width=\textwidth]{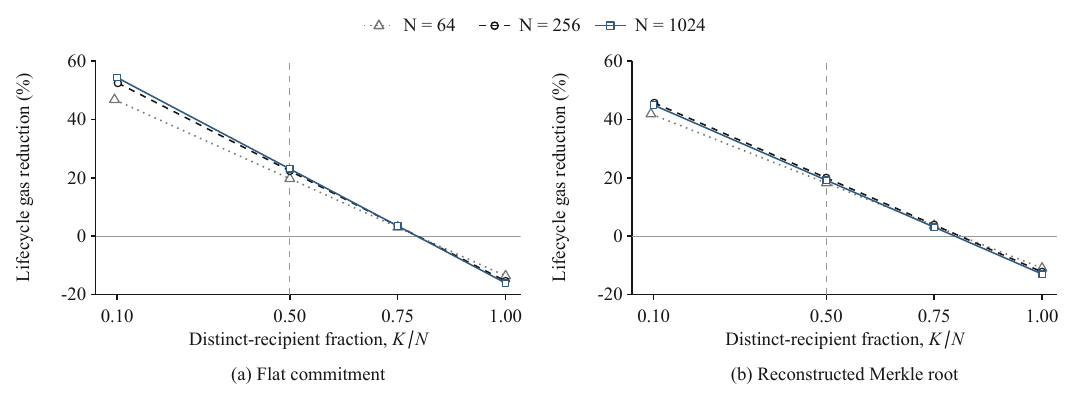}
\caption{Complete confirmatory matrix for combined execution: mean paired lifecycle-gas reduction (\%) relative to direct execution, with 95\% intervals over five matched seeds. Positive values save gas; negative values are regressions. Markers show all 24 measured cells; line segments guide the eye, without estimating an unmeasured crossover. Low-reuse points use the exact fractions $6/64$, $26/256$ and $102/1024$. The vertical dashed line marks the frozen $2K=N$ cutoff: the rule selects combined execution at or to its left for the tested sizes, and direct execution to its right.}
\label{fig:region}
\end{figure*}

Encoding alone reduced submitted bytes but increased gas (Fig.~\ref{fig:ablation}). With a flat commitment, it increased lifecycle gas by 6.88\% despite matching the combined method's input length. Coalescing writes while retaining the full address array reduced gas by 52.23\%. Combining both mechanisms yielded the 54.33\% reduction. The reconstructed-root results show the same ordering.

The byte decomposition explains why gas and input length move differently. Encoding replaces repeated full addresses with the dictionary and two-byte selectors, while preserving all full-width amounts. Writes-only execution adds its grouping witness to the original array, increasing input length to 71,172 bytes. It still saves gas under the tested schedule. Eliminating repeated balance updates, rather than reducing bytes alone, accounts for the main measured benefit.

These ablations include their validation costs. Encoding-only execution checks dictionary use, and writes-only execution verifies the additional full-address witness. They isolate mechanisms within a common implementation; they do not establish a lower bound over every possible encoding or aggregation algorithm.

\subsection{RQ3: Benefit region and conservative selection}

Fig.~\ref{fig:region} shows every size and reuse setting, including regressions. At $N=1024$ and $K=512$, lifecycle reductions were 23.04\% and 19.18\% for flat and Merkle commitments, respectively. At $K=768$, positive savings remained smaller. With all recipients distinct, combined execution instead increased gas by 16.05\% and 12.97\%. Its input length also increased to 67,908 bytes.

The region at or to the left of the dashed line is selected by the rule frozen before confirmation: use combined execution when $N\geq64$ and $2K\leq N$. Applying this rule to the 120 matched manifests produced no observed regression against direct execution. Its equally weighted mean saving across this designed matrix was 17.02\%. As with aggregate benchmark summaries~\cite{benchstats}, that average depends on the chosen weighting and is not an estimate for a production workload mixture.

The largest gap to the best measured variant was 4.03\%, reflecting opportunities deliberately left unused near the crossover. The plotted cells do not locate an exact break-even threshold between tested settings. Selector results reuse measured executions and do not count as additional chain trials.

\subsection{RQ4: Recipient order and pre-existing balances}
\begin{figure}[t]
\centering
\includegraphics[width=\robustnesswidth]{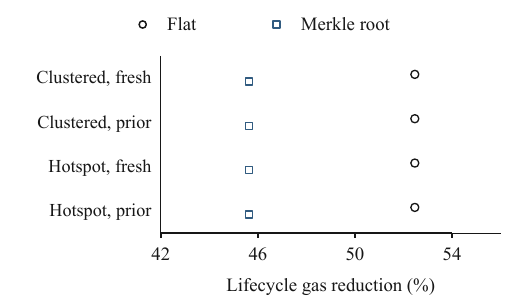}
\caption{All eight order/state robustness cells at $N=256$, $K=26$. Points show mean paired gas reductions with 95\% intervals from three seeds; intervals are smaller than markers. ``Prior'' means balances populated by an earlier successful batch, not within-transaction warm access. Displayed equality reflects rounding and the tested gas schedule.}
\label{fig:robustness}
\end{figure}

The additional 48 workloads used clustered or single-hotspot assignments, fresh or pre-populated balances, two commitment modes, and direct or combined execution. Each cell used three matched seeds. Pre-population transactions remain in the raw evidence but are excluded from the compared lifecycle.

Fig.~\ref{fig:robustness} shows all eight mode/order/state comparisons. Mean reductions ranged from 45.64\% to 52.47\%. Neither ordering nor prior balance state changed the displayed reduction within each commitment mode at two-decimal precision. All final balances and ordered event payloads matched expectations. This finding concerns the tested application and gas schedule; it does not establish platform-independent storage costs.

\subsection{Adversarial and boundary checks}
All 86 new on-chain cases matched their specified outcomes. Rejection cases covered malformed dictionaries and selectors, recipient substitution, changed amounts, overflow, false grouping witnesses, insufficient authority or funds, foreign commitments and cross-entrypoint replay. Rejected transactions retained the inspected application state and no settlement logs.

One targeted case exchanged unequal amounts between two positions of the same recipient. Final recipient balances would remain identical, but commitment verification rejected the altered obligation sequence. Valid cases covered $N=1,3,7,17$, repeated and unique recipients, both commitments and all four representations. These finite implementation checks complement the conditional proof; they are not machine-checked security verification.

\section{Discussion and Limitations}
\subsection{Semantic and platform boundaries}
The transformation separates the authorized obligations from their execution representation. Authenticating the original positions permits grouped balance updates while preserving the event stream. Approving a net-payment list could simplify execution, but would change the authorization object and answer a different workflow question.

Equivalence depends on additive credits and the absence of external calls. Fee-on-transfer tokens, callbacks, per-transfer policy checks and order-sensitive logic require a separate semantic argument. An application balance update does not establish completion of an external payment.

The ablations distinguish fewer submitted bytes from fewer balance updates. Their validation overhead is part of the measured design, not a lower bound over all possible optimizations. No representation dominates across the tested reuse range. The frozen selector deliberately leaves some beneficial cases unused; a different compiler or gas schedule requires recalibration.

\subsection{External validity}
Synthetic reuse fractions are experimental factors, not estimates of enterprise workloads. Deployment requires representative manifests and confirmation of their authorization and audit requirements. Repetitions characterize one deployment; four nodes share one host and failure domain.

The study does not establish saturated throughput, tail latency under load, fault recovery or independent-host scalability. Human approval, key custody and business legitimacy remain outside the measured interval. The different concurrency policy of the preceding individual driver also precludes a matched latency comparison.

\section{Conclusion}
Recipient aggregation can preserve an already approved manifest when execution reconstructs and authenticates every original position. Under the stated assumptions, grouped credits retain the commitment, final ledger state and ordered events. Matched ablations identify balance-write coalescing as the main measured benefit, while the full reuse matrix exposes its adverse region. Practical value depends on the deployment's gas schedule and recipient-reuse distribution.

\bibliographystyle{elsarticle-num}
\bibliography{references}
\end{document}